\documentclass[sn-mathphys-num]{sn-jnl}

\usepackage{amsmath,amssymb,amsfonts,bm}
\usepackage{graphicx}
\usepackage{booktabs}
\usepackage{array}
\usepackage{microtype}
\usepackage{placeins}
\usepackage[dvipsnames]{xcolor}

\numberwithin{equation}{section}

\newcommand{\Vhat}{\widehat V}
\newcommand{\Fcal}{\mathcal F}
\newcommand{\Lcal}{\mathcal L}
\newcommand{\Heff}{\mathcal H_{\rm eff}}
\newcommand{\Sm}{S_m}
\newcommand{\dd}{\mathrm d}

\newcommand{\maybeincludegraphics}[2][]{%
  \IfFileExists{#2}{%
    \includegraphics[#1]{#2}%
  }{%
    \fbox{%
      \parbox[c][0.25\textheight][c]{0.78\textwidth}{\centering
        Figure file not found:\\[3pt]
        \texttt{\detokenize{#2}}%
      }%
    }%
  }%
}

\begin{document}

\title[Constitutive branches and optical degeneracy]{Constitutive branches and optical degeneracy in magnetically charged black-hole configurations from nonlinear electrodynamics with Lorentz-violating vacua}

\author*[1]{\fnm{C. A.} \sur{Escobar}}
\email{carlos.escobar@xanum.uam.mx}

\author[1]{\fnm{Marco} \sur{Maceda}}
\email{mmac@xanum.uam.mx}

\author[1]{\fnm{Rom\'an} \sur{Linares}}
\email{lirr@xanum.uam.mx}

\affil*[1]{\orgdiv{Departamento de F\'isica},
\orgname{Universidad Aut\'onoma Metropolitana-Iztapalapa},
\orgaddress{\street{Av. Ferrocarril San Rafael Atlixco 186},
\postcode{09310},
\city{Ciudad de M\'exico},
\country{M\'exico}}}

\abstract{
We study magnetically charged, static, and spherically symmetric configurations of general relativity coupled to gauge-invariant nonlinear electrodynamics in the Pleba\'nski first-order formulation. The resulting branch structure arises from the nonlinear constitutive map relating the physical electromagnetic invariant \(\Fcal\) to the Pleba\'nski invariant \(P\), with dynamics specified by a single-invariant Hamiltonian potential \(\Vhat(P)\). The physical magnetic charge is introduced through \(F_{\theta\phi}=Q_m\sin\theta\), so that \(\Fcal(r)=Q_m^2/(2r^4)\), while \(P\) is determined implicitly by \(\Fcal=P\Vhat_P^2\). We show that the magnetic-vacuum condition \(\Sm(P_0)=\Vhat_P(P_0)+2P_0\Vhat_{PP}(P_0)=0\) simultaneously identifies a stationary point of the effective Hamiltonian, a critical point of the constitutive map, and a degeneracy of the extraordinary optical cone. When the strong branch reaches this vacuum, the critical point defines a strong-branch optical-degeneracy radius \(r_c\). This radius is neither a curvature singularity nor a spacetime horizon; its relevance is determined by comparison with the outer horizon of the weak exterior geometry. We analyze three two-parameter Pleba\'nski models and derive their mass functions, weak-field Reissner--Nordstr\"om behavior, strong-branch critical radii, and local strong-field behavior. The rational asymmetric model gives the clearest hidden/exposed transition, while the logarithmic and exponential models are compared through critical-data and mass-window tables. The main result is not black-hole regularization, but the emergence of branch-dependent optical-degeneracy radii associated with stable Lorentz-violating magnetic vacua.
}

\maketitle

\section{Introduction}
\label{sec:introduction}

Nonlinear electrodynamics (NLED), beginning with the Born--Infeld
model~\cite{BornInfeld1934} and its subsequent developments~\cite{BialynickiBirula1983},
provides a natural setting in which electromagnetic vacuum structure, effective propagation, and gravitational backreaction are controlled by the same
constitutive law. In Maxwell theory the constitutive relation is linear and
small electromagnetic disturbances propagate on the light cone of the spacetime metric. In a generic nonlinear electromagnetic theory, by contrast, the characteristic structure depends on the background field. The analysis of wave propagation and characteristic surfaces in NLED has a long
history~\cite{Boillat1970,Novello2000,ObukhovRubilar2002,Schellstede2016},
and is closely connected with causality, birefringence, unitarity, and
energy-condition constraints~\cite{ShabadUsov2011,RussoTownsend2023,RussoTownsend2024Causality}.
This makes NLED a useful framework for studying optical effective geometries,
causal restrictions, charge screening, and black-hole configurations sourced by nonlinear electromagnetic fields.

When coupled to general relativity, NLED also provides a framework for studying
regular black-hole geometries and singularity-resolution mechanisms. The
Ay\'on-Beato--Garc\'ia solutions showed that nonlinear electromagnetic matter can
support exact regular black-hole geometries~\cite{AyonBeatoGarcia1998,AyonBeatoGarcia1999}; in particular, the Bardeen geometry can be interpreted as a nonlinear magnetic-monopole solution~\cite{AyonBeatoGarcia2000Bardeen}. More general nonsingular black-hole scenarios and reconstruction methods have also been developed in this context~\cite{Hayward2006,BalartVagenas2014,FanWang2016}. Bronnikov later clarified important restrictions on regular electric and magnetic configurations, including the special role of magnetic sectors and the behavior required of the NLED Lagrangian in the strong-field limit~\cite{Bronnikov2001,Bronnikov2017,Bronnikov2022}. These results also emphasize that regularity of the spacetime metric and regularity of the electromagnetic effective geometry are logically distinct issues. In several NLED models the electromagnetic effective geometry may develop singular or degenerate behavior even when the spacetime metric itself is regular~\cite{Dymnikova2004,Schellstede2016}.

A different motivation comes from duality and conformal structure in nonlinear electrodynamics. Electric-magnetic duality rotations in interacting electromagnetic theories provide a useful organizing principle~\cite{GibbonsRasheed1995}, and their coupling to Einstein gravity has been studied in the Pleba\'nski framework~\cite{SalazarGarciaPlebanski1987}. More recently, ModMax electrodynamics, the nonlinear conformal and duality-invariant extension of Maxwell theory~\cite{Bandos2020,Kosyakov2020}, has provided a modern example in which the metric sector can remain closely related to the Reissner--Nordstr\"om family, while the electromagnetic perturbative sector retains nontrivial optical information~\cite{FloresAlfonso2020,RussoTownsend2024Causality}. This illustrates a useful lesson: even if a black-hole metric has a familiar Reissner--Nordstr\"om-like form, the nonlinear constitutive structure can carry independent physical content.

The present work follows a complementary direction. Instead of imposing conformal invariance or duality symmetry, we consider gauge-invariant Pleba\'nski NLED models that admit nontrivial magnetic vacua. These vacua arise in the Hamiltonian first-order formulation~\cite{Plebanski1970,EscobarPotting2020B,EscobarPotting2020}. The interpretation of nonzero tensorial backgrounds as Lorentz-violating vacua is naturally connected with the broader framework of spontaneous Lorentz breaking in field theory and gravity~\cite{Kostelecky2004,BluhmKostelecky2005}, including models in which antisymmetric tensor fields or nonlinear gauge constraints generate preferred backgrounds~\cite{AltschulBaileyKostelecky2010,EscobarMartinRuiz2017}. In a previous Hamiltonian analysis~\cite{LVVacuaWork}, three two-parameter potentials---a rational asymmetric model, a logarithmic model, and an exponential model---were found to satisfy, in appropriate parameter regions, three simultaneous requirements: the effective Hamiltonian is bounded from below, there exists a nonzero
magnetic vacuum \(P_0>0\), and the corresponding Hessian of the effective Hamiltonian is positive semidefinite. Such a vacuum spontaneously selects a magnetic background and therefore breaks Lorentz invariance.

In the curved configurations considered below, Lorentz breaking is understood in the same local Hamiltonian sense as in the flat-space analysis. A nonzero magnetic vacuum selects a preferred magnetic direction in the local tangent frame, while the monopole configuration can nevertheless preserve the global spherical symmetry of the spacetime. We do not claim that the resulting metric develops a global anisotropic signature or a direct Standard-Model-Extension phenomenology for external observers. The role of the Lorentz-violating vacuum in the present problem is instead active at the constitutive level: the same stability conditions that select \(P_0\) also make it a critical
point of the constitutive map in Eq.~\eqref{eq:map-intro} and determine the
optical structure discussed below.

Our goal is to understand what becomes of these magnetic Lorentz-violating vacua when the same theories are coupled to gravity and probed by a physical magnetic charge. We introduce the charge through the electromagnetic field strength,
\begin{equation}
F_{\theta\phi}=Q_m\sin\theta,
\label{eq:F-theta-phi-intro}
\end{equation}
so that, for a static spherically symmetric geometry,
\begin{equation}
\Fcal(r) \equiv \frac14F_{\mu\nu}F^{\mu\nu}=\frac{Q_m^2}{2r^4}.
\label{eq:F-r-intro}
\end{equation}
The nonlinear potential, however, is written in terms of the Pleba\'nski invariant \(P\). The relation between \(P\) and the physical invariant \(\Fcal\) is not imposed by hand; it follows from the Pleba\'nski constitutive equation \cite{Plebanski1970}. In the single-invariant sector,
\begin{equation}
F^{\mu\nu}=-\Vhat_P P^{\mu\nu},
\label{eq:constitutive-intro}
\end{equation}
and therefore
\begin{equation}
\Fcal=P\Vhat_P^2.
\label{eq:map-intro}
\end{equation}
Here $\Vhat_P \equiv d\Vhat/dP$ with $\Vhat$ the Hamiltonian potential of the NLED. Thus, the magnetically charged configuration probes the nonlinear constitutive map
\(P\mapsto \Fcal(P)\). Branches arise only when this map is inverted, locally or
parametrically, to determine \(P(r)\) from the physical invariant
\(\Fcal(r)=Q_m^2/(2r^4)\). Only in Maxwell theory, or in special sectors where
\(\Vhat_P^2=1\), does one recover the direct identification
\(P=Q_m^2/(2r^4)\).

The central observation is that the stable magnetic vacuum $P_0$, arising from the condition \cite{EscobarPotting2020B}
\begin{equation}
\Sm(P_0) \equiv \Vhat_P(P_0)+2P_0\Vhat_{PP}(P_0)=0
\label{eq:Sm-intro}
\end{equation}
also controls the derivative of the constitutive map,
\begin{equation}
\frac{\dd\Fcal}{\dd P}=\Vhat_P\Sm.
\label{eq:dFdP-intro}
\end{equation}
Hence, if \(\Vhat_P(P_0)\neq0\), a stable magnetic vacuum is a critical point of \(P\mapsto\Fcal(P)\). The same combination enters the extraordinary optical mode. As derived explicitly in Sec.~\ref{sec:optical}, for propagation perpendicular to a magnetic background it is convenient to introduce the branch diagnostic
\begin{equation}
\chi(P)\equiv \frac{\Sm(P)}{\Vhat_P(P)}=\frac{1}{v_\perp^2}
\label{eq:chi-intro}
\end{equation}
where \(v_\perp\) is the transverse extraordinary-mode velocity defined in Eq.~\eqref{eq:vperp-def}. It vanishes at \(P=P_0\). Later, we interpret \(\chi(P_0)=0\) not as ordinary propagation with infinite physical speed, but as a degeneracy of the regular effective-cone description.

In the magnetically charged configuration, this critical point determines a
radial scale \(r_c\). Because the constitutive map need not be globally
invertible, the meaning of this radius requires some care. In the branch
construction developed below, \(r_c\) is the radial position associated with
the strong-field branch that reaches the Lorentz-violating magnetic vacuum. At
the same radial coordinate, the weak exterior branch, to be defined precisely later, generally corresponds to a
different value of \(P\). Therefore, the hidden/exposed classification used in
this work compares the strong-branch optical-degeneracy radius with the outer
horizon of the weak exterior geometry.

The new ingredient in the present work is the gravitational and branch-space
embedding of these Hamiltonian vacua. In this setting, the vacuum structure
identified in the flat-space theory becomes a diagnostic of the constitutive
and optical behavior of magnetically charged NLED backgrounds.

The manuscript is organized as follows. Section~\ref{sec:plebanski} summarizes the Pleba\'nski first-order formulation, the constitutive map, and the Hamiltonian stability conditions for magnetic Lorentz-violating vacua. Section~\ref{sec:bh} constructs magnetically charged constitutive branches using the physical magnetic charge. Section~\ref{sec:optical} derives the optical-degeneracy condition without requiring a global closed-form inverse \(P(\Fcal)\). Section~\ref{sec:models} presents the rational, logarithmic, and exponential models and their weak- and strong-field behavior. Section~\ref{sec:numerical-branches} uses the rational model as the main numerical example, while the logarithmic and exponential models are compared by tables. Section~\ref{sec:hidden-exposed} discusses the hidden/exposed classification of the strong-branch optical-degeneracy radius. We close with conclusions and outlook in Sec.~\ref{sec:conclusions}. Appendix~\ref{app:numerical-branch-plots} describes the parametric construction of the branch plots, and Appendix~\ref{app:mass-integral} gives the evaluation and regularization of the mass integral.

\section{Pleba\'nski nonlinear electrodynamics and magnetic vacua}
\label{sec:plebanski}

\subsection{First-order formulation and constitutive map}

We work in the single-invariant Pleba\'nski first-order formulation \cite{Plebanski1970}. The independent electromagnetic variables are the antisymmetric tensor \(P_{\mu\nu}\) and the gauge potential \(A_\mu\). The nonlinear dynamics is encoded in a Hamiltonian-type potential
\begin{equation}
\Vhat=\Vhat(P),
\qquad
P=\frac14P_{\mu\nu}P^{\mu\nu}.
\label{eq:Pdef}
\end{equation}
In terms of electric displacement \(\mathbf D\) and magnetic intensity \(\mathbf H\),
\begin{equation}
P=\frac12\left(\mathbf H\cdot\mathbf H-\mathbf D\cdot\mathbf D\right).
\label{eq:P-HD}
\end{equation}
It will be useful to write \(h=\mathbf H\cdot\mathbf H\) and \(d=\mathbf D\cdot\mathbf D\), so that \(P=(h-d)/2\).

The constitutive relation between the field strength and the Pleba\'nski tensor is
\begin{equation}
F^{\mu\nu}=-\Vhat_P P^{\mu\nu}.
\label{eq:F-P-constitutive}
\end{equation}
Squaring this relation gives
\begin{equation}
\Fcal=P\Vhat_P^2,
\qquad
\Fcal=\frac14F_{\mu\nu}F^{\mu\nu}.
\label{eq:Fmap}
\end{equation}
The Lagrangian representation, when it exists locally, is obtained parametrically through \cite{LVVacuaWork}
\begin{equation}
\Lcal(P)=-\Vhat(P)+2P\Vhat_P(P),
\qquad
\Fcal(P)=P\Vhat_P(P)^2.
\label{eq:parametric-LF}
\end{equation}
This parametrization is the representation used below. The multivaluedness discussed in what follows is not a multivaluedness of the fundamental Hamiltonian theory. The theory is defined by the single-valued Pleba\'nski potential $\Vhat(P)$. Multivaluedness appears only when one attempts to invert the constitutive map $\Fcal=P\Vhat_P^2$ in order to express $P$ as a function of the physical invariant $\Fcal$, or equivalently when one attempts to construct a global single-valued Lagrangian $\Lcal(\Fcal)$. We therefore use $P$ as a parameter and specify the relevant branch whenever a local inverse is required.

The local invertibility of the constitutive map is determined by
\begin{equation}
\frac{\dd\Fcal}{\dd P}
=\Vhat_P^2+2P\Vhat_P\Vhat_{PP}
=\Vhat_P\left(\Vhat_P+2P\Vhat_{PP}\right).
\label{eq:dF-dP}
\end{equation}
Recalling that
\begin{equation}
\Sm(P)=\Vhat_P+2P\Vhat_{PP},
\label{eq:Sm-def}
\end{equation}
we obtain
\begin{equation}
\frac{\dd\Fcal}{\dd P}=\Vhat_P\Sm.
\label{eq:dF-dP-Sm}
\end{equation}
A zero of \(\Sm\) is therefore a critical point of the constitutive map, provided \(\Vhat_P\neq0\) at that point.

\subsection{Effective Hamiltonian and magnetic vacuum stability}

Using the rotationally invariant variables introduced above,
\(h=\mathbf H\cdot\mathbf H\) and \(d=\mathbf D\cdot\mathbf D\), with
\(P=(h-d)/2\), the reduced effective Hamiltonian density is \cite{EscobarPotting2020B,EscobarPotting2020}
\begin{equation}
\Heff(h,d)=-h\Vhat_P(P)+\Vhat(P).
\label{eq:Heff}
\end{equation}
This is a function on the full reduced electromagnetic phase space. The purely
magnetic sector is the restriction
\begin{equation}
d=0,
\qquad
h>0,
\qquad
P=\frac h2>0.
\label{eq:magnetic-sector}
\end{equation}

The restriction \(d=0\) is not an additional stability assumption. It selects the
purely magnetic sector relevant for the magnetically charged configurations studied
below. Indeed, the physical charge is introduced through
\(F_{\theta\phi}=Q_m\sin\theta\), with no electric charge. Consequently the electric
displacement vanishes, \(\mathbf D=0\), and hence \(d=\mathbf D\cdot\mathbf D=0\).
Allowing \(d\neq0\) would correspond to electric or dyonic configurations, which are
outside the scope of the present work. The condition \(d=0\) specifies the background
sector, not the class of fluctuations used in the stability test. The magnetic vacuum
is evaluated at \(d_0=0\), but local stability is tested in the full reduced phase space
\((h,d)\), including small electric-displacement fluctuations around \(d_0=0\). This
is why the electric coefficient \(\mathcal H_d\) enters the Hessian conditions below.

A nontrivial magnetic vacuum corresponds to a local stable point with
\begin{equation}
d_0=0,
\qquad
h_0>0,
\qquad
P_0=\frac{h_0}{2}>0.
\label{eq:P0-def}
\end{equation}
Equivalently, \(h_0=\mathbf H_0\cdot\mathbf H_0\) with \(\mathbf H_0\neq0\). 

Although \(\Heff\) depends on the magnetic field only through
\(h=\mathbf H\cdot\mathbf H\), the stationarity condition is imposed with
respect to the components \(H_i\). Since
\[
\frac{\partial h}{\partial H_i}=2H_i,
\qquad
\frac{\partial P}{\partial H_i}=H_i,
\]
one obtains, on the purely magnetic sector \(d=0\), where \(h=2P\),
\begin{equation}
\left.
\frac{\partial\Heff}{\partial H_i}
\right|_{d=0}
=
-H_i\left[\Vhat_P(P)+2P\Vhat_{PP}(P)\right]
=
-H_i\Sm(P).
\label{eq:stationarity-H}
\end{equation}
Thus, for a nonzero magnetic vacuum with \(H_{0i}\neq0\) for at least one component,
the stationarity condition requires
\begin{equation}
\Sm(P_0)=0.
\label{eq:vacuum-Sm}
\end{equation}

The local stability conditions obtained from the Hessian of \(\Heff\) around the
magnetic vacuum can be summarized as \cite{LVVacuaWork}
\begin{equation}
P_0>0,
\qquad
\Sm(P_0)=0,
\qquad
\mathcal{H}_d>0,
\qquad
\mathcal{H}_{hh}>0.
\label{eq:stability}
\end{equation}
Here \(\mathcal{H}_d\) denotes the coefficient of the electric quadratic fluctuation,
while \(\mathcal{H}_{hh}\) denotes the second derivative along the magnetic invariant
\(h\). Using the magnetic-vacuum condition \(\Sm(P_0)=0\), one finds
\begin{equation}
\mathcal{H}_d
=
\left.
\frac{\partial\Heff}{\partial d}
\right|_{(h_0,0)}
=
-\Vhat_P(P_0),
\qquad
\mathcal{H}_{hh}
=
\left.
\frac{\partial^2\Heff}{\partial h^2}
\right|_{(h_0,0)}
=
-\frac14\Sm'(P_0).
\label{eq:Hd-Hhh}
\end{equation}
Therefore stability implies
\begin{equation}
\Vhat_P(P_0)<0,
\qquad
\Sm'(P_0)<0.
\label{eq:stability-signs}
\end{equation}
Using Eq.~\eqref{eq:dF-dP-Sm}, the second derivative of the constitutive map at \(P_0\) is
\begin{equation}
\left.\frac{\dd^2\Fcal}{\dd P^2}\right|_{P_0}
=
\Vhat_{PP}(P_0)\Sm(P_0)+\Vhat_P(P_0)\Sm'(P_0)
=
\Vhat_P(P_0)\Sm'(P_0)>0.
\label{eq:F-second-min}
\end{equation}
A stable magnetic Lorentz-violating vacuum is therefore a local minimum of the constitutive map.

This observation has an immediate consequence for a regular weak-field sector. If \(\Vhat_P(0)\neq0\), then \(\Fcal(0)=0\) and \(\Fcal'(0)=\Vhat_P(0)^2>0\). On the other hand, Eqs.~\eqref{eq:Fmap}, \eqref{eq:dF-dP-Sm}, and \eqref{eq:F-second-min} show that the stable vacuum satisfies \(\Fcal(P_0)=P_0\Vhat_P(P_0)^2>0\), \(\Fcal'(P_0)=0\), and \(\Fcal''(P_0)>0\). Hence \(\Fcal'(P)\) must change sign at least once in the interval \(0<P<P_0\), so there is at least one preceding turning point \(P_-<P_0\). For the class of models considered here, the separation of the asymptotically weak branch from the stable magnetic vacuum is consequently not a numerical accident, but a structural consequence of combining a regular weak-field sector with the magnetic-vacuum stability conditions.

This separation has a direct radial interpretation. In
the models considered here, the stable magnetic vacuum lies beyond a preceding
turning point of the constitutive map and is not continuously connected to the
asymptotically weak exterior branch. The gravitational embedding thus places
the broken-symmetry vacuum in a distinct radial constitutive sector.

\section{Magnetically charged constitutive branches}
\label{sec:bh}

\subsection{Geometry and physical magnetic charge}

We consider a static, spherically symmetric spacetime,
\begin{equation}
\dd s^2=-f(r)\dd t^2+\frac{\dd r^2}{f(r)}+r^2\dd\Omega^2,
\qquad
f(r)=1-\frac{2m(r)}{r}.
\label{eq:metric}
\end{equation}
When horizons are present, we denote by \(r_+\) the outer horizon of the
weak exterior geometry, namely the largest positive root of
\begin{equation}
f(r_+)=0.
\label{eq:outer-horizon-def}
\end{equation}
We use units and normalization such that the Maxwell magnetic solution is recovered as
\(f(r)=1-2M/r+Q_m^2/r^2\). Equivalently, the Einstein equation for the mass function is written as
\begin{equation}
m'(r)=r^2\rho(r).
\label{eq:einstein-normalization}
\end{equation}
Here $\rho(r)$ is the density of matter sourcing the gravitational field. The physical magnetic charge is introduced by
\begin{equation}
F_{\theta\phi}=Q_m\sin\theta,
\label{eq:Ftheta}
\end{equation}
which automatically satisfies \(\dd F=0\). For the metric~\eqref{eq:metric},
\begin{equation}
F_{\mu\nu}F^{\mu\nu} =\frac{2Q_m^2}{r^4},
\qquad
\Fcal(r)=\frac{Q_m^2}{2r^4}.
\label{eq:Fmagnetic}
\end{equation}

\subsection{Implicit Pleba\'nski profile}

The Pleba\'nski invariant is determined by the constitutive map,
\begin{equation}
\frac{Q_m^2}{2r^4}=P(r)\Vhat_P(P(r))^2.
\label{eq:implicit-P}
\end{equation}

This equation may have several positive solutions for \(P\) at the same radius.
We therefore interpret the magnetic configurations as branches of the
constitutive map. On each branch, the radial coordinate is obtained from
\begin{equation}
r(P)=
\left[
\frac{Q_m^2}{2P\Vhat_P(P)^2}
\right]^{1/4}.
\label{eq:rP-branch}
\end{equation}
with \(P\) restricted to the interval defining that branch.

The qualifier ``weak exterior'' refers to the inverse branch connected to the
weak-field limit,
\[
\Fcal\to0,
\qquad
P_{\rm w}(\Fcal)\to0.
\]
As follows from Eq.~\eqref{eq:Fmagnetic}, this limit corresponds, for the
magnetic configuration considered here, to spatial infinity, \(r\to\infty\).
We denote the corresponding radial parametrization by \(r_{\rm w}(P)\). This is
the branch used to construct the exterior metric and to define the outer horizon
\(r_+\).

By contrast, the ``strong'' branch refers to the inverse branch selected by the
strong-field limit,
\[
\Fcal\to\infty,
\qquad
P_{\rm s}(\Fcal)\to\infty,
\]
or equivalently by the local limit \(r\to0\). We denote its radial
parametrization by \(r_{\rm s}(P)\). In the models studied below this
strong-field branch contains the Lorentz-violating magnetic vacuum \(P=P_0\).
The corresponding radial position is defined by
\[
r_c=r_{\rm s}(P_0),
\qquad
\text{equivalently}\qquad
P_{\rm s}(r_c)=P_0.
\]
Thus \(r_+\) is associated with the weak exterior geometry, whereas \(r_c\) is
the radial image of the magnetic vacuum on the strong-field branch.

Because the configurations considered here are static, following a branch inward from spatial infinity refers to radial continuation of the profile \(P(r)\), not to time evolution. The present analysis does not prescribe a dynamical jump between inverse branches when such a continuation reaches a turning point.

\subsection{Energy density and mass equation}

The energy density on the full reduced phase space is the effective Hamiltonian density,
\begin{equation}
\rho(h,d)=\Heff(h,d)=-h\Vhat_P(P)+\Vhat(P).
\label{eq:rho-full}
\end{equation}
For the purely magnetic branch, \(d=0\) and \(h=2P\), and hence
\begin{equation}
\rho_m(P)=\Vhat(P)-2P\Vhat_P(P).
\label{eq:rho-magnetic}
\end{equation}
Equivalently, using Eq.~\eqref{eq:parametric-LF}, one has \(\rho_m=-\Lcal\) in the purely magnetic sector. This equality is not a general identity on the full reduced phase space.

The mass equation is
\begin{equation}
m'(r)=r^2\rho_m(P(r)).
\label{eq:mprime}
\end{equation}
Writing \(M=m(\infty)\) for the asymptotic mass of the weak exterior geometry,
one obtains
\begin{equation}
m(r)=M-I(r),
\qquad
I(r):=\int_r^\infty x^2\rho_m(P(x))\,\dd x .
\label{eq:m-integral}
\end{equation}
Therefore
\begin{equation}
f(r)=1-\frac{2M}{r}+\frac{2I(r)}{r}.
\label{eq:f-general}
\end{equation}
When the metric is evaluated parametrically along the weak exterior branch, we
write
\begin{equation}
I_{\rm w}(P):=I(r_{\rm w}(P)),
\qquad
f_{\rm w}(P;M)=1-\frac{2M}{r_{\rm w}(P)}
+\frac{2I_{\rm w}(P)}{r_{\rm w}(P)}.
\label{eq:f-weak-parametric}
\end{equation}
Here \(r_{\rm w}(P)\) denotes the radial function obtained from the inverse
branch connected to the weak-field limit. In expressions where no confusion is
possible, we omit the subscript and write simply \(r(P)\) and \(I(P)\) for the
weak exterior branch.

The Maxwell limit provides a useful normalization check. If \(\Vhat(P)=-P\), then \(\Vhat_P=-1\), \(P=\Fcal\), and \(\rho_m=P\). Equation~\eqref{eq:f-general} becomes
\begin{equation}
f(r)=1-\frac{2M}{r}+\frac{Q_m^2}{r^2},
\label{eq:RN-limit}
\end{equation}
which is the magnetically charged Reissner--Nordstr\"om geometry.

\section{Optical degeneracy without globally inverting \texorpdfstring{\(P(\Fcal)\)}{P(F)}}
\label{sec:optical}

The effective-metric description of one-invariant NLED is usually expressed through derivatives of \(\Lcal(\Fcal)\). Here the fundamental object is \(\Vhat(P)\), and \(P(\Fcal)\) may fail to be globally single-valued. On any regular branch of the constitutive map one can nevertheless work parametrically:
\begin{equation}
\Lcal(P)=-\Vhat(P)+2P\Vhat_P(P),
\qquad
\Fcal(P)=P\Vhat_P(P)^2.
\label{eq:optical-parametric}
\end{equation}
Then
\begin{equation}
\frac{\dd\Lcal}{\dd P}=\Vhat_P+2P\Vhat_{PP}=\Sm(P),
\qquad
\frac{\dd\Fcal}{\dd P}=\Vhat_P\Sm.
\label{eq:dL-dF-parametric}
\end{equation}
On a regular branch, where \(\Vhat_P\Sm\neq0\),
\begin{equation}
\Lcal_\Fcal=\frac{\dd\Lcal/\dd P}{\dd\Fcal/\dd P}=\frac{1}{\Vhat_P},
\qquad
\Lcal_{\Fcal\Fcal}
= -\frac{\Vhat_{PP}}{\Vhat_P^3\Sm}.
\label{eq:LF-LFF}
\end{equation}
For a purely magnetic background, the extraordinary mode propagating perpendicular to the magnetic field is controlled by \cite{LVVacuaWork}
\begin{equation}
v_\perp^2=\frac{\Lcal_\Fcal+2\Fcal\Lcal_{\Fcal\Fcal}}{\Lcal_\Fcal}.
\label{eq:vperp-def}
\end{equation}
Using Eqs.~\eqref{eq:LF-LFF} and \(\Fcal=P\Vhat_P^2\), one obtains
\begin{equation}
v_\perp^2
=1-\frac{2P\Vhat_{PP}}{\Sm}
=\frac{\Vhat_P}{\Vhat_P+2P\Vhat_{PP}}
=\frac{\Vhat_P}{\Sm}.
\label{eq:vperp}
\end{equation}
We therefore introduce the branch diagnostic
\begin{equation}
\chi(P)=\frac1{v_\perp^2}=\frac{\Sm(P)}{\Vhat_P(P)}.
\label{eq:chi}
\end{equation}
At a stable magnetic vacuum, \(\Sm(P_0)=0\), and hence
\begin{equation}
\chi(P_0)=0.
\label{eq:chi-zero}
\end{equation}
Strictly speaking, Eq.~\eqref{eq:vperp} is valid only on regular portions of a
branch, where \(\Vhat_P\Sm\neq0\). Therefore \(\chi(P)\) should be understood as
a branch diagnostic obtained by continuation from regular points, not as the
inverse square of an ordinary propagation speed at \(P=P_0\). The limit
\(\chi(P)\to0\) as \(P\to P_0\) signals that the regular extraordinary
effective-cone description becomes degenerate at the magnetic vacuum.

Near the magnetic vacuum, the branch structure can be made explicit by expanding
the constitutive map around \(P_0\). Since \(\Sm(P_0)=0\), one has
\[
\Fcal(P)=\Fcal(P_0)+\frac12\Fcal''(P_0)(P-P_0)^2+\cdots,
\qquad
\Fcal''(P_0)=\Vhat_P(P_0)\Sm'(P_0).
\]
For a stable magnetic vacuum, \(\Vhat_P(P_0)<0\) and \(\Sm'(P_0)<0\), see~(\ref{eq:stability-signs}), and therefore
\(\Fcal''(P_0)>0\). Thus \(P_0\) is a local minimum of the constitutive map.
Locally, the inverse relation has the square-root form
\[
P-P_0
\simeq
\pm
\left[
\frac{2(\Fcal-\Fcal(P_0))}{\Vhat_P(P_0)\Sm'(P_0)}
\right]^{1/2}.
\]
This makes explicit why the magnetic vacuum is a branch point of the constitutive
description. Moreover,
\[
\chi(P)=\frac{\Sm(P)}{\Vhat_P(P)}
\simeq
\frac{\Sm'(P_0)}{\Vhat_P(P_0)}(P-P_0),
\]
so the optical diagnostic vanishes linearly as the strong branch approaches the
stable magnetic vacuum.

A full perturbative analysis near \(P_0\) would require studying the highest-derivative
part of the linearized field equations, namely their principal symbol, without
assuming a regular inverse \(P(\Fcal)\). We do not attempt that
analysis here; the quantity \(\chi\) is used only as a diagnostic of the breakdown
of the regular effective-cone description.

The radial value associated with the magnetic vacuum is
\begin{equation}
r_c=
\left[
\frac{Q_m^2}{2P_0\Vhat_P(P_0)^2}
\right]^{1/4}.
\label{eq:rc-definition}
\end{equation}
This radius is evaluated on the branch that reaches \(P=P_0\). The
hidden/exposed terminology used below is defined by comparing this radius with
the outer horizon \(r_+\) of the weak exterior geometry:
\[
r_c>r_+ \quad \text{(radially exposed)},\qquad
r_c<r_+ \quad \text{(hidden)}.
\]
This comparison is a radial branch-space diagnostic. It does not imply that
\(r_c\) is a curvature singularity, a geometric horizon, or a point where the
weak exterior branch itself becomes optically degenerate.

\section{Explicit Pleba\'nski models}
\label{sec:models}

We now specify the three two-parameter Pleba\'nski potentials used in the numerical analysis. In each case the physical magnetic charge fixes \(\Fcal(r)=Q_m^2/(2r^4)\), while the Pleba\'nski invariant is obtained from \(\Fcal=P\Vhat_P^2\). The weak-field limit \(P\to0\) determines the asymptotic charge normalization on the weak exterior branch. The limit \(P\to\infty\), instead, characterizes the local strong-field behavior of the corresponding branch. In the present work this strong-field analysis should not be interpreted as a complete global extension through all branches, but as a diagnostic of whether the model contains a mechanism capable of regularizing the magnetic core.

\subsection{Rational asymmetric model}
\label{subsec:rational-model}

The rational asymmetric model is
\begin{equation}
\Vhat_{\rm rat}(P)=-P+\frac{\lambda P^3}{1+\eta P^2}.
\label{eq:V-rat}
\end{equation}
The effective Hamiltonian is bounded from below and a stable magnetic vacuum exists in the region \cite{LVVacuaWork}
\begin{equation}
\lambda>0,
\qquad
\frac98\lambda\leq \eta < \left(\frac{25+5\sqrt5}{16}\right)\lambda.
\label{eq:rat-region}
\end{equation}
The magnetic-vacuum equation, $\Sm(P_0)=0$, can be written as a cubic equation in \(P_0^2\):
\begin{equation}
(\eta^3-\eta^2\lambda)P_0^6+3\eta^2P_0^4+(3\eta-15\lambda)P_0^2+1=0.
\label{eq:rat-P0-eq}
\end{equation}
The stable vacuum is the largest positive root in the allowed parameter region.

For \(P\to0\), \(\Vhat_{{\rm rat},P}\to-1\), and therefore \(\Fcal(P)\sim P\). The rational model has the standard Reissner--Nordstr\"om charge normalization at large radius,
\begin{equation}
f_{\rm rat}(r)=1-\frac{2M}{r}+\frac{Q_m^2}{r^2}+\cdots.
\label{eq:rat-asymptotic}
\end{equation}
For \(P\to\infty\),
\begin{equation}
\Vhat_{{\rm rat},P}\to -a_{\rm rat},
\qquad
a_{\rm rat}=1-\frac{\lambda}{\eta}>0,
\label{eq:arat}
\end{equation}
and the local strong-field branch has Reissner--Nordstr\"om-like divergent behavior with a modified coefficient,
\begin{equation}
f_{\rm rat}(r)\sim1-\frac{2 M_{\rm s}}{r}+\frac{Q_m^2}{a_{\rm rat}r^2}.
\label{eq:rat-central}
\end{equation}
Thus the rational model does not contain a strong-field mechanism that regularizes the magnetic core. Its value lies instead in providing a clean and wide numerical example of the branch-dependent optical-degeneracy mechanism.

\subsection{Logarithmic model}
\label{subsec:log-model}

The logarithmic model is
\begin{equation}
\Vhat_{\log}(P)=-P-\frac{\lambda}{\eta}\ln(1+\eta P).
\label{eq:V-log}
\end{equation}
For the magnetic sector considered here, \(P>0\). Hence the logarithmic domain condition \(1+\eta P>0\) is automatically satisfied when \(\eta>0\). The stable and bounded-below region is \cite{LVVacuaWork}
\begin{equation}
\lambda>8,
\qquad
\eta>0.
\label{eq:log-region}
\end{equation}
The two positive roots of \(\Sm(P)=0\) are
\begin{equation}
P_\pm=\frac{\lambda-2\pm\sqrt{\lambda(\lambda-8)}}{2\eta},
\label{eq:log-Ppm}
\end{equation}
with the stable vacuum given by the larger root \(P_0=P_+\).

At weak field,
\begin{equation}
\Vhat_{\log,P}(0)=-(1+\lambda),
\qquad
\Fcal(P)\sim(1+\lambda)^2P.
\label{eq:log-weak}
\end{equation}
The asymptotic metric is therefore screened,
\begin{equation}
f_{\log}(r)=1-\frac{2M}{r}+\frac{Q_m^2}{(1+\lambda)r^2}+\cdots.
\label{eq:log-asymptotic}
\end{equation}
At strong field, \(\Vhat_{\log,P}\to-1\) and \(\Fcal(P)\sim P\). The local strong-field branch remains Reissner--Nordstr\"om-like, up to subleading logarithmic corrections. Thus the logarithmic model does not provide a regularizing mechanism for the magnetic core.

\subsection{Exponential model}
\label{subsec:exp-model}

The exponential model is
\begin{equation}
\Vhat_{\exp}(P)=-P-\frac{\lambda}{\eta}\left(1-e^{-\eta P}\right).
\label{eq:V-exp}
\end{equation}
It is smooth for all positive magnetic \(P\). The effective Hamiltonian is bounded from below and a stable magnetic vacuum exists for \cite{LVVacuaWork}
\begin{equation}
\eta>0,
\qquad
\lambda>\frac{e^{3/2}}{2}.
\label{eq:exp-region}
\end{equation}
The two positive roots of \(\Sm(P)=0\) can be written with Lambert's function~\cite{Abramowitz:1965}. The stable vacuum is the larger root,
\begin{equation}
P_0=\frac{1-2W_{-1}\left(-\frac{e^{1/2}}{2\lambda}\right)}{2\eta},
\label{eq:exp-P0}
\end{equation}
while the smaller root is obtained from the principal branch \(W_0\).

As in the logarithmic model, \(\Vhat_{\exp,P}(0)=-(1+\lambda)\) in the weak-field limit, so the asymptotic magnetic charge is screened at large distances
\begin{equation}
f_{\exp}(r)=1-\frac{2M}{r}+\frac{Q_m^2}{(1+\lambda)r^2}+\cdots.
\label{eq:exp-asymptotic}
\end{equation}
In the strong-field limit, \(e^{-\eta P}\to0\), \(\Vhat_{\exp,P}\to-1\), and again the local strong-field branch is Reissner--Nordstr\"om-like rather than de Sitter-like, the latter commonly associated with a regular behaviour at small distances. Therefore the exponential model, despite the saturation of its nonlinear correction, does not provide a regularizing mechanism for the magnetic core.

\FloatBarrier

\subsection{Common behavior}
\label{subsec:common-behavior}

The three models share the same qualitative mechanism. Each admits a stable
magnetic vacuum \(P_0>0\) satisfying \(\Sm(P_0)=0\), and therefore each has a
critical point of the constitutive map and a corresponding strong-branch
optical-degeneracy radius. Their differences appear in the weak-field charge
normalization and in the local strong-field behavior. These leading asymptotic
limits are summarized in Table~\ref{tab:asymptotic-behavior}.

\begin{table}[!htbp]
\centering
\renewcommand{\arraystretch}{1.25}
\setlength{\tabcolsep}{5pt}
\begin{tabular}{l c c}
\toprule
Model & Weak-field behavior \(P\to0\) & Local strong-field behavior \(P\to\infty\) \\
\midrule
Rational &
\(\displaystyle f(r)\sim 1-\frac{2M_{\rm w}}{r}+\frac{Q_m^2}{r^2}\) &
\(\displaystyle f(r)\sim 1-\frac{2M_{\rm s}}{r}+\frac{Q_m^2}{a_{\rm rat}r^2}\) \\
Logarithmic &
\(\displaystyle f(r)\sim 1-\frac{2M_{\rm w}}{r}+\frac{Q_m^2}{(1+\lambda)r^2}\) &
\(\displaystyle f(r)\sim 1-\frac{2M_{\rm s}}{r}+\frac{Q_m^2}{r^2}+\cdots\) \\
Exponential &
\(\displaystyle f(r)\sim 1-\frac{2M_{\rm w}}{r}+\frac{Q_m^2}{(1+\lambda)r^2}\) &
\(\displaystyle f(r)\sim 1-\frac{2M_{\rm s}}{r}+\frac{Q_m^2}{r^2}+\cdots\) \\
\bottomrule
\end{tabular}
\caption{Asymptotic behavior of the representative Pleba\'nski models. Here
\(a_{\rm rat}=1-\lambda/\eta>0\). The parameter \(M_{\rm w}\) denotes the
asymptotic mass on the weak exterior branch, while \(M_{\rm s}\) denotes the local mass
parameter appearing in the strong-branch expansion. The logarithmic and
exponential models display weak-field charge screening, while the rational model
reproduces the standard weak-field magnetic coefficient. In the local strong-field
regime, the logarithmic and exponential models approach the unscreened
Reissner--Nordstr\"om coefficient, whereas the rational model gives the enhanced
coefficient \(Q_m^2/a_{\rm rat}\). Thus none of these models provides a
de Sitter-like magnetic core.}
\label{tab:asymptotic-behavior}
\end{table}

The rational model reproduces the standard magnetic Reissner--Nordstr\"om
coefficient on the weak exterior branch, whereas the logarithmic and exponential
models display weak-field screening, \(Q_{\rm eff}^2=Q_m^2/(1+\lambda)\). In the
local strong-field regime the pattern is reversed in the following sense: the
logarithmic and exponential models approach the unscreened Reissner--Nordstr\"om
coefficient \(Q_m^2\), while the rational model contains the enhanced coefficient
\(Q_m^2/a_{\rm rat}\). Since \(0<a_{\rm rat}<1\) in the stable parameter region,
this corresponds to a strong-field amplification of the magnetic term rather than
screening. Nevertheless, all three models remain locally Reissner--Nordstr\"om-like
and none produces a finite magnetic density. Thus, the role of these models is not
to provide regular black-hole cores, but to exhibit the relation between stable
Lorentz-violating magnetic vacua, multivalued constitutive maps, and
branch-dependent optical degeneracy.

\FloatBarrier
\section{Numerical branch structure}
\label{sec:numerical-branches}

The numerical construction is performed parametrically. Instead of solving
Eq.~\eqref{eq:implicit-P} globally for \(P(r)\), we use the branch
parametrization~\eqref{eq:rP-branch}. This parametrization displays the
different inverse branches as intervals in \(P\), separated by the critical
points of the constitutive map.

\subsection{Rational model as a representative wide-window case}
\label{subsec:rational-numerics}

We use the rational asymmetric model as the main numerical example because it gives a considerably wider exposed mass window than the logarithmic and exponential examples. We take
\begin{equation}
\lambda=1,
\qquad
\eta=1.5,
\qquad
Q_m=1.
\label{eq:rat-numerical-params}
\end{equation}
This point lies in the admissible region~\eqref{eq:rat-region}. The two relevant positive roots of \(\Sm(P)=0\) are
\begin{equation}
P_-=0.319447,
\qquad
P_0=1.092658.
\label{eq:rat-roots-numerical}
\end{equation}
The smaller root \(P_-\) is the turning point of the weak constitutive branch, while \(P_0\) is the stable magnetic Lorentz-violating vacuum.

\begin{figure}[t]
\centering
\maybeincludegraphics[width=0.75\textwidth]{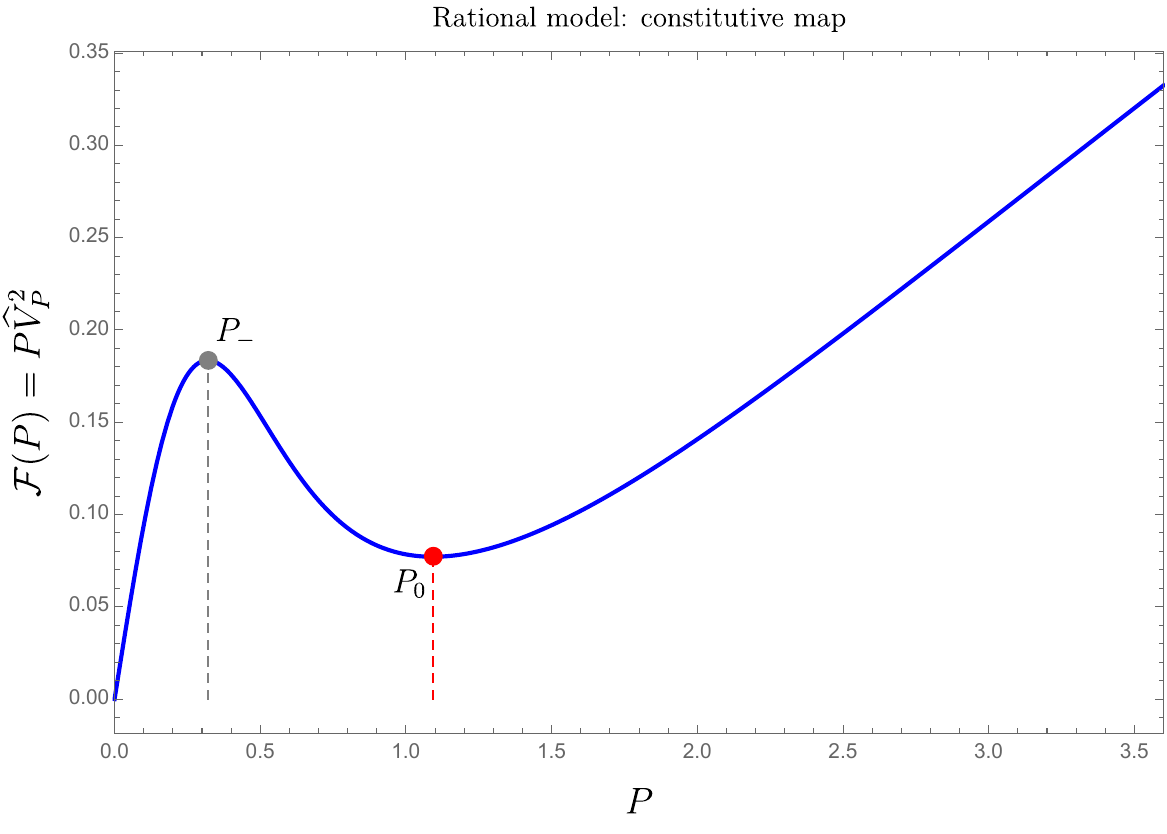}
\caption{Rational asymmetric model: constitutive map \(\Fcal(P)=P\Vhat_P^2\) for \(\lambda=1\), \(\eta=1.5\). The point \(P_-\) marks the turning point of the weak branch, while \(P_0\) is the stable magnetic Lorentz-violating vacuum.}
\label{fig:rat-constitutive}
\end{figure}

Figure~\ref{fig:rat-constitutive} shows the constitutive map. The maximum at \(P_-\) and the minimum at \(P_0\) generate the multibranch structure. The magnetic vacuum is therefore not an ordinary point of the constitutive relation; it lies at a critical point where the local inverse \(P(\Fcal)\) ceases to be regular.

\begin{figure}[t]
\centering
\maybeincludegraphics[width=0.68\textwidth]{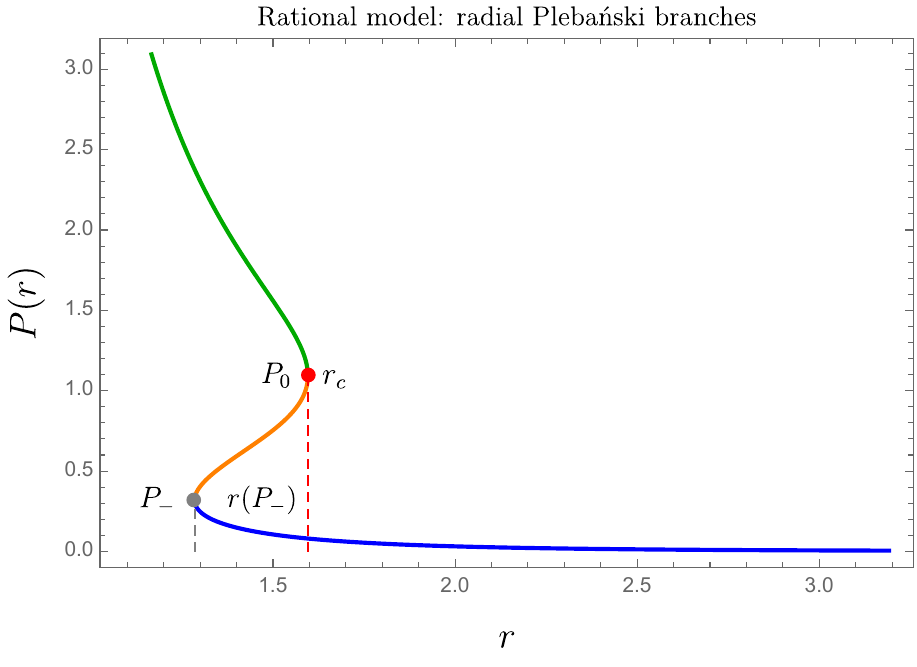}
\caption{Rational asymmetric model: radial Pleba\'nski branches generated by
\(\Fcal(r)=Q_m^2/(2r^4)\), for \(\lambda=1\), \(\eta=1.5\), and \(Q_m=1\).
The weak branch (blue line) is connected to spatial infinity, the intermediate
branch connects the critical regions, and the strong branch (green line)
contains the stable magnetic vacuum \(P_0\). The strong-branch
optical-degeneracy radius is \(r_c=r(P_0)\).}
\label{fig:rat-branches}
\end{figure}

Through \(\Fcal(r)=Q_m^2/(2r^4)\), the constitutive map is converted into
radial branches, as shown in Fig.~\ref{fig:rat-branches}. For the present
parameters,
\begin{equation}
r(P_-)=1.284721,
\qquad
r_c=r(P_0)=1.595779.
\label{eq:rat-radii}
\end{equation}
The figure shows that the weak exterior branch ends at the first turning point
\(P_-\), while the strong-field branch reaches the magnetic vacuum \(P_0\).
At the same radial value \(r_c\), the weak exterior branch gives
\begin{equation}
P_{\rm w}(r_c)=0.080112,
\label{eq:rat-Pwrc}
\end{equation}
which differs from \(P_0=1.092658\). This numerical mismatch illustrates that
the horizon calculation and the optical-degeneracy diagnostic are evaluated on
different inverse branches.

\begin{figure}[t]
\centering
\maybeincludegraphics[width=0.78\textwidth]{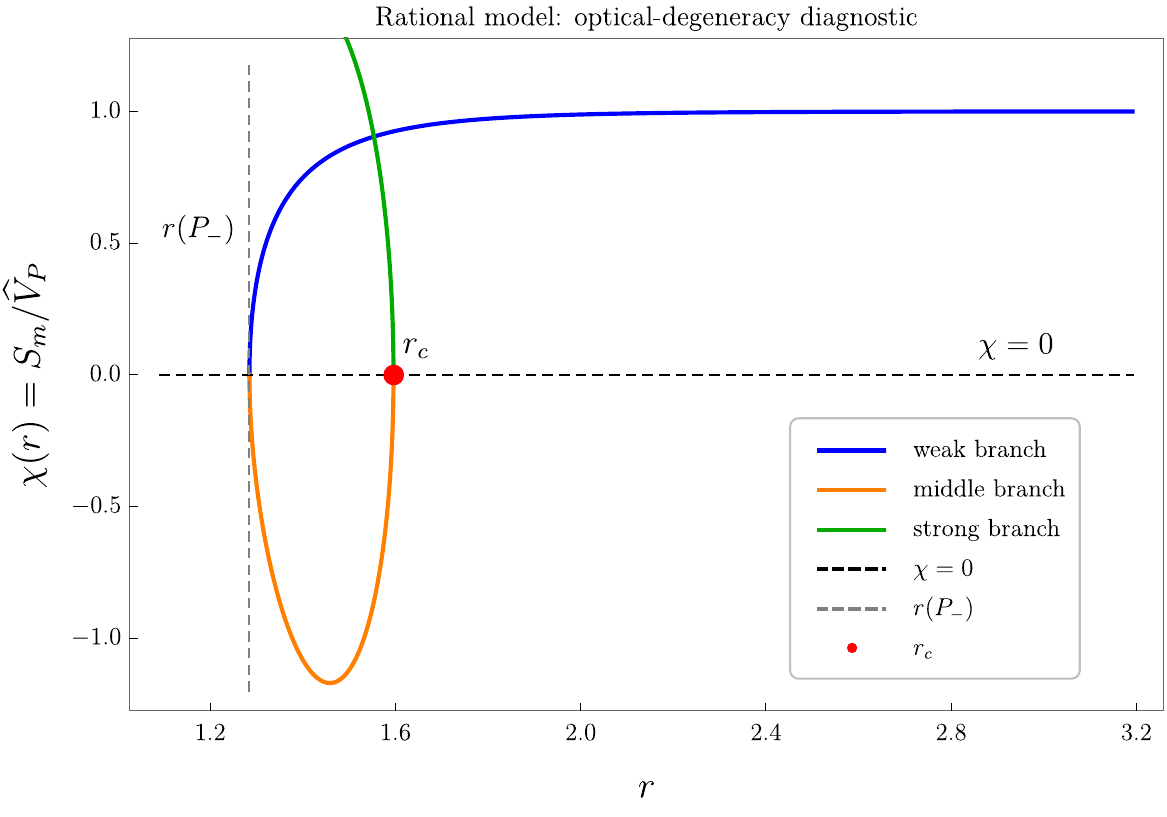}
\caption{Rational asymmetric model: optical-degeneracy diagnostic \(\chi=\Sm/\Vhat_P\) along the radial branches. The zero at the strong-branch point \(P=P_0\) gives the radius \(r_c\). This zero signals degeneracy of the extraordinary characteristic cone on the strong branch reaching the magnetic vacuum.}
\label{fig:rat-chi}
\end{figure}

The optical diagnostic is plotted branch by branch in Fig.~\ref{fig:rat-chi}. The zero at \(P_-\) is associated with the turning point of the constitutive map. The zero of interest for the present construction is the one at \(P_0\), because it corresponds to the stable magnetic vacuum. Therefore
\begin{equation}
\chi\bigl(P_{\rm s}(r_c)\bigr)=\chi(P_0)=0
\label{eq:rat-chi-zero}
\end{equation}
on the strong branch, where \(P_{\rm s}(r)\) denotes the Pleba\'nski invariant evaluated on the strong branch. 

By contrast, evaluating Eq.~\eqref{eq:chi} at the weak-branch value in Eq.~\eqref{eq:rat-Pwrc} gives
\[
\chi\!\left(P_{\rm w}(r_c)\right)\simeq0.924.
\]
Thus, at the same radial coordinate \(r_c\), the strong branch reaches the optical degeneracy while the weak-branch diagnostic remains finite and nonzero.

The mass threshold \(M_{\rm crit}\) is defined on the weak exterior branch.
For a fixed value of \(P\) on this branch, the metric function 
can be written parametrically as
\[
f_{\rm w}(P;M)
=
1-\frac{2M}{r_{\rm w}(P)}
+
\frac{2I_{\rm w}(P)}{r_{\rm w}(P)},
\qquad
I_{\rm w}(P):=I(r_{\rm w}(P)).
\]
Here \(r_{\rm w}(P)\) is the radial parametrization restricted to the inverse
branch connected to the weak-field limit. Solving \(f_{\rm w}(P;M)=0\) for
\(M\) gives the corresponding horizon-mass function
\[
M_h(P)
=
\frac{1}{2}
\left[
r_{\rm w}(P)+2I_{\rm w}(P)
\right].
\]
The critical mass is then defined as the minimum of this function along the
weak branch,
\[
M_{\rm crit}
=
\min_{0<P\leq P_-} M_h(P).
\]
Thus \(M_{\rm crit}\) is the threshold mass for the formation of an outer
horizon in the weak exterior geometry.

The quantity denoted by \(M(r_c)\) is not evaluated on the strong branch.
It is the value of the weak-branch horizon-mass function at the weak-branch
point whose radial coordinate equals \(r_c\). More explicitly, if
\(P_{\rm w}(r_c)\) is defined by
\[
r_{\rm w}\bigl(P_{\rm w}(r_c)\bigr)=r_c,
\]
then
\[
M(r_c)=M_h\bigl(P_{\rm w}(r_c)\bigr).
\]

The exposed mass window is therefore
\[
\Delta M_{\rm exp}=M(r_c)-M_{\rm crit}.
\]
For \(M_{\rm crit}<M<M(r_c)\), the outer horizon satisfies \(r_+<r_c\), so
the strong-branch optical-degeneracy radius is radially exposed. For
\(M>M(r_c)\), one has \(r_+>r_c\), and the strong-branch critical radius is hidden behind
the weak-exterior horizon.

\begin{figure}[t]
\centering
\maybeincludegraphics[width=0.78\textwidth]{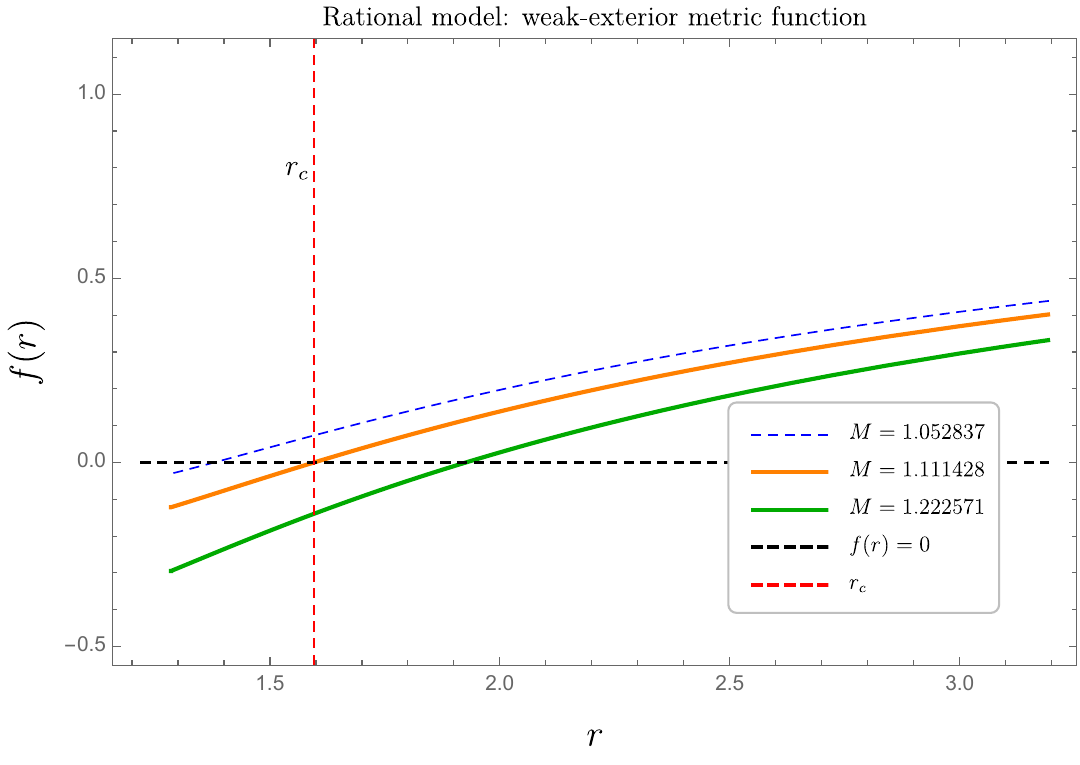}
\caption{Rational asymmetric model: weak-exterior metric function for representative masses around the exposed/hidden transition. The dashed horizontal line denotes \(f(r)=0\), and the vertical dashed line marks the strong-branch optical-degeneracy radius \(r_c\). The transition occurs at \(M=M(r_c)\), where \(r_+=r_c\). For \(M_{\rm crit}<M<M(r_c)\), one has \(r_+<r_c\); for \(M>M(r_c)\), one has \(r_+>r_c\).}
\label{fig:rat-metric}
\end{figure}

The weak-exterior metric function is evaluated using the mass integral described in Appendix~\ref{app:mass-integral}. The outer horizon is the largest positive root of \(f(r)=0\). The mass values relevant for the rational example are
\begin{equation}
M_{\rm crit}=1.033306,
\qquad
M(r_c)=1.111428,
\qquad
\Delta M_{\rm exp}=0.078122.
\label{eq:rat-mass-window}
\end{equation}
The relative width is
\begin{equation}
\frac{\Delta M_{\rm exp}}{M_{\rm crit}}=0.075604.
\label{eq:rat-relative-window}
\end{equation}
This relatively large value of \(\Delta M_{\rm exp}/M_{\rm crit}\) makes the
rational model a visually clear representative case for the hidden/exposed
transition. Figure~\ref{fig:rat-metric} displays the corresponding weak-exterior
metric functions for representative masses around this transition. The outer
horizon is read from the intersections with \(f(r)=0\). For the lower-mass
black-hole case the intersection lies to the left of \(r_c\), so \(r_+<r_c\)
and the strong-branch optical-degeneracy radius is radially exposed. At
\(M=M(r_c)\), the intersection occurs precisely at \(r_c\). For larger masses
the intersection moves to the right of \(r_c\), so \(r_+>r_c\) and the
strong-branch degeneracy is hidden behind the weak-exterior horizon.

\begin{figure}[h]
\centering
\maybeincludegraphics[width=0.75\textwidth]{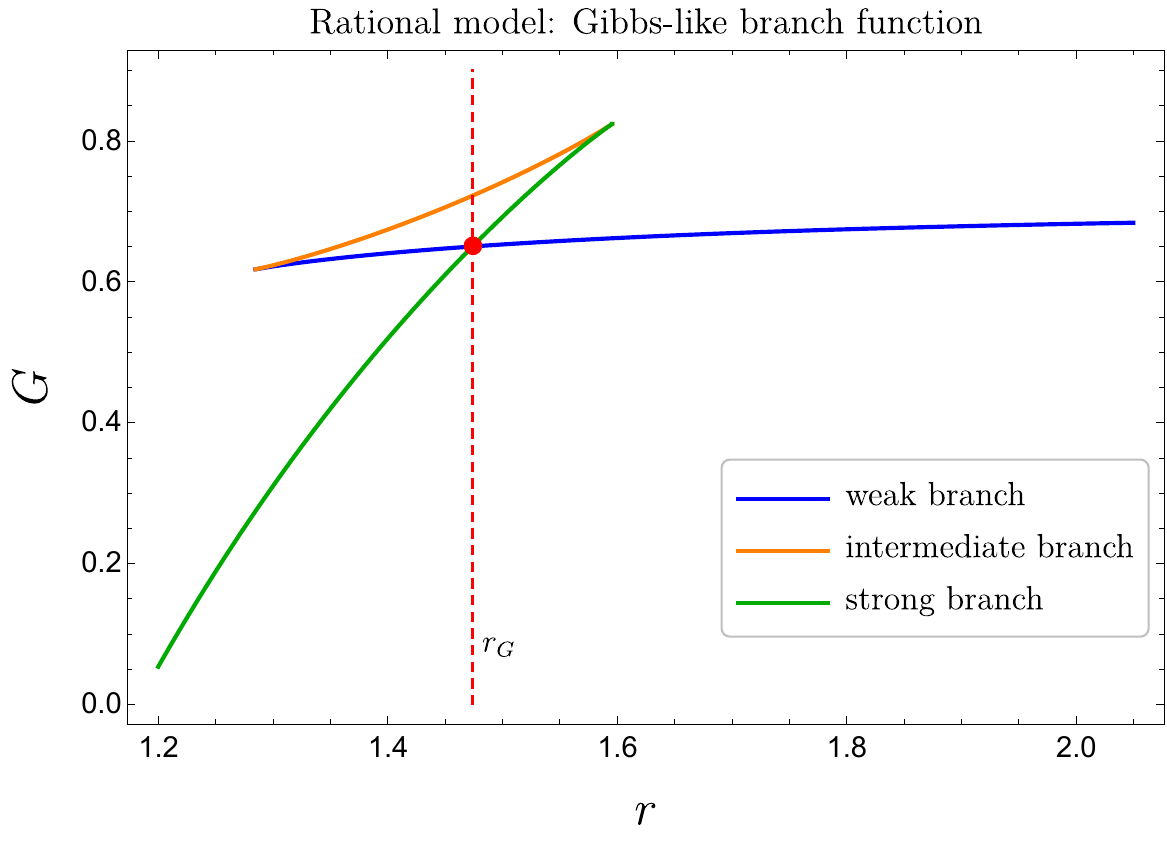}
\caption{Auxiliary Gibbs-like branch function \(G\) for the rational asymmetric model with \(\lambda=1\), \(\eta=1.5\), and \(Q_m=1\). The multivalued curve develops a swallow-tail structure analogous to the branch structure appearing in first-order-transition free-energy diagrams. The construction is used here only as a diagnostic of branch selection and does not provide a dynamical prescription for transitions between constitutive branches.}
\label{fig:gibbs}
\end{figure}

It is worthwhile to note that the multibranch profile in Fig.~\ref{fig:rat-branches} is reminiscent of the branch structure encountered in first-order phase transitions. To make this analogy explicit, we introduce an auxiliary Gibbs-like branch function \(G\) parametrically through
\begin{equation}
G(P)-G(P_{\rm ref})
=
\int_{P_{\rm ref}}^{P}
\widetilde P\,
\frac{\dd r(\widetilde P)}{\dd\widetilde P}\,
\dd\widetilde P,
\label{eq:gibbs-branch-function}
\end{equation}
so that \(\dd G/\dd r=P\) on every regular segment of the parametric curve. For the parameters in Eq.~\eqref{eq:rat-numerical-params}, the resulting multivalued curve is shown in Fig.~\ref{fig:gibbs} and develops a swallow-tail structure. This construction is intended only as an analogy with branch selection in first-order transitions. The quantity \(G\) is not identified here with a thermodynamic free energy, and no dynamical prescription for a transition between constitutive branches is assumed. Rather, the swallow-tail makes explicit that reaching the branch containing the magnetic vacuum requires an additional branch-selection principle beyond the asymptotically weak exterior solution.

The crossing of the relevant branches occurs at \(r_G\simeq1.47396\). If a branch-selection principle analogous to the minimum-free-energy prescription of an ordinary first-order transition were imposed, the selected envelope would change slope at this point. Establishing whether such a prescription follows from the underlying field dynamics is outside the scope of the present static analysis.

\subsection{Comparison with logarithmic and exponential models}
\label{subsec:model-comparison}

The same numerical pipeline was applied to the logarithmic and exponential models. The logarithmic model is analytically transparent, but for the representative parameters used below its exposed mass window is very narrow. The exponential model gives an intermediate case. Tables~\ref{tab:critical-comparison} and~\ref{tab:mass-comparison} summarize the critical data and mass windows for the three models.

\begin{table}[htbp]
\centering
\renewcommand{\arraystretch}{1.20}
\setlength{\tabcolsep}{3pt}
\begin{tabular}{l c c c c c c c c c}
\toprule
Model & $\lambda$ & $\eta$ & $Q_m$ & $P_-$ & $P_0$ & $\mathcal{F}(P_-)$ & $\mathcal{F}(P_0)$ & $r(P_-)$ & $r_c$ \\
\midrule
Rational & $1$ & $1.5$ & $1$ & $0.319447$ & $1.092658$ & $0.183541$ & $0.077104$ & $1.284721$ & $1.595779$ \\
Logarithmic & $10$ & $1$ & $1$ & $1.763932$ & $6.236068$ & $37.618034$ & $35.381966$ & $0.339542$ & $0.344784$ \\
Exponential & $5$ & $1$ & $1$ & $0.701722$ & $3.349852$ & $8.491564$ & $4.628415$ & $0.492601$ & $0.573303$ \\
\bottomrule
\end{tabular}
\caption{Critical constitutive and radial data for the three representative models. The smaller root \(P_-\) marks the weak-branch turning point, while the larger root \(P_0\) is the stable magnetic vacuum. The radius \(r(P_-)\) is the radial location of the weak-branch turning point, and \(r_c=r(P_0)\) is the strong-branch optical-degeneracy radius.}
\label{tab:critical-comparison}
\end{table}

\begin{table}[htbp]
\centering
\renewcommand{\arraystretch}{1.20}
\begin{tabular}{l c c c c}
\toprule
Model & $M_{\rm crit}$ & $M(r_c)$ & $\Delta M_{\rm exp}$ & $\Delta M_{\rm exp}/M_{\rm crit}$ \\
\midrule
Rational & $1.033306$ & $1.111428$ & $7.8122\times10^{-2}$ & $7.5604\times10^{-2}$ \\
Logarithmic & $0.308720$ & $0.308793$ & $7.2523\times10^{-5}$ & $2.3491\times10^{-4}$ \\
Exponential & $0.419747$ & $0.433748$ & $1.4001\times10^{-2}$ & $3.3345\times10^{-2}$ \\
\bottomrule
\end{tabular}
\caption{Mass windows for the representative models. A positive \(\Delta M_{\rm exp}=M(r_c)-M_{\rm crit}\) means that there exists a mass interval in which the strong-branch critical radius is outside the weak-exterior horizon. Here \(M(r_c)\equiv M_h(P_{\rm w}(r_c))\), where \(P_{\rm w}(r_c)\) is the weak-branch value whose radial coordinate equals the strong-branch radius \(r_c\). The rational model gives the widest window among the three examples and is therefore used for the main figures.}
\label{tab:mass-comparison}
\end{table}

The hierarchy in Table~\ref{tab:mass-comparison} explains our choice of representative figures. The rational model has the widest relative mass window and makes the hidden/exposed transition visually clear. The logarithmic model, although analytically simple, has a very narrow window for \(\lambda=10\), \(\eta=1\). The exponential model has a wider window than the logarithmic model but does not improve on the rational case for graphical purposes.

\section{Hidden and exposed strong-branch radii}
\label{sec:hidden-exposed}

The comparison between \(r_c\) and \(r_+\) answers two related questions. The first is whether, for fixed nonlinear parameters, a radially exposed mass interval exists. This is controlled by
\begin{equation}
\Delta M_{\rm exp}=M(r_c)-M_{\rm crit}.
\label{eq:DeltaMexp}
\end{equation}
If \(\Delta M_{\rm exp}>0\), then
\begin{equation}
M_{\rm crit}<M<M(r_c)
\label{eq:exposed-window}
\end{equation}
defines black-hole configurations for which \(r_+<r_c\). In this interval, the strong-branch optical-degeneracy radius is radially exposed. If \(\Delta M_{\rm exp}\leq0\), the same radius is hidden as soon as a horizon forms.

The second question concerns a particular black-hole configuration for each
choice of the model parameters \((\lambda,\eta)\). To compare configurations at
a fixed distance from the horizon-formation threshold, we write
\begin{equation}
M=\mu M_{\rm crit}(\lambda,\eta).
\label{eq:mu-def}
\end{equation}
For each point in parameter space, one computes the corresponding outer horizon
\(r_+(\lambda,\eta;\mu)\) and compares it with \(r_c(\lambda,\eta)\). The configuration is classified as radially exposed if \(r_c>r_+\), and hidden if \(r_c<r_+\). This classification depends on the nonlinear parameters and on the mass, and should be understood as a radial branch-space diagnostic rather than as a local statement about the weak exterior branch. In particular, at \(r=r_c\) the weak branch generally has \(P_{\rm w}(r_c)\neq P_0\), so the optical degeneracy belongs to the strong branch that reaches the magnetic vacuum.

Consequently, and as explicitly illustrated by Eq.~\eqref{eq:rat-Pwrc}, a probe whose propagation remains on the weak exterior branch does not encounter a critical optical event at \(r=r_c\). The weak-branch optical properties may of course differ smoothly from their Maxwell values, but no singular lensing, time-delay, or shadow feature is implied specifically by the strong-branch condition \(P_{\rm s}(r_c)=P_0\). The term ``radially exposed'' therefore refers to the branch-space placement of the strong-branch degeneracy relative to the weak-exterior horizon, rather than to direct observability by weak-branch photons.

The absence of direct weak-branch access does not by itself render the strong branch unphysical. It is a local constitutive sector of the same single-valued Pleba\'nski Hamiltonian theory; what remains undetermined is whether it is selected as part of a global configuration connected to the asymptotically weak exterior.

\begin{figure}[!htbp]
\centering
\maybeincludegraphics[width=0.6\textwidth]{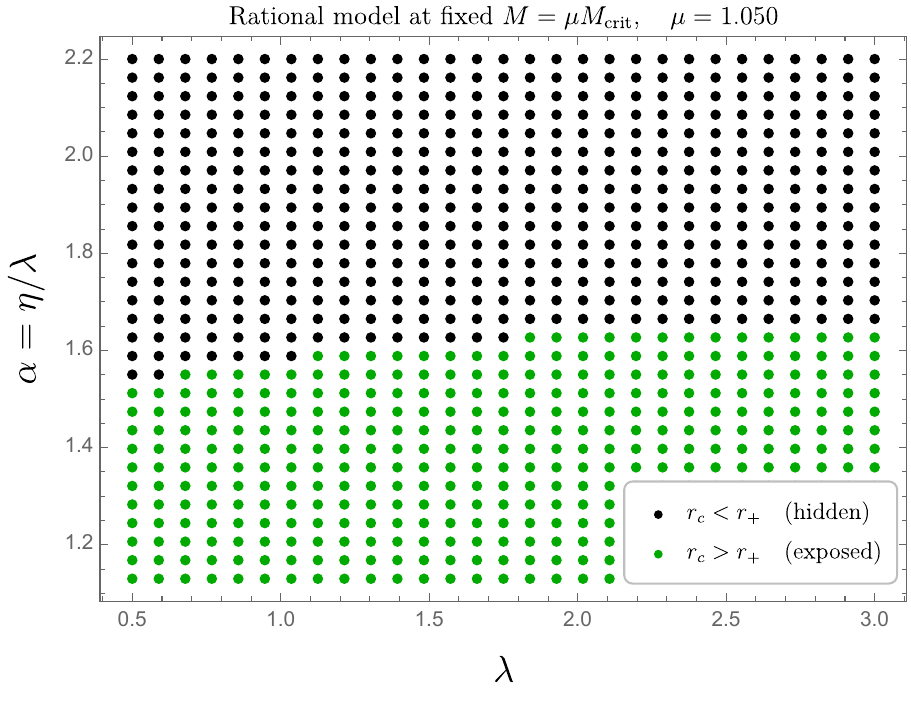}
\caption{Rational asymmetric model: hidden/exposed classification in the
\((\lambda,\alpha)\) plane, with \(\alpha=\eta/\lambda\), at fixed relative
mass \(M=\mu M_{\rm crit}\), with \(\mu=1.050\). Only points in the stability
region~\eqref{eq:rat-region} are shown. Black points correspond to \(r_c<r_+\),
where the strong-branch optical-degeneracy radius is hidden behind the
weak-exterior horizon. Green points correspond to \(r_c>r_+\), where that
strong-branch critical radius is radially exposed.}
\label{fig:rat-hidden-exposed}
\end{figure}

Figure~\ref{fig:rat-hidden-exposed} shows this classification for the rational
model in the \((\lambda,\alpha)\) plane, with \(\alpha=\eta/\lambda\), at fixed
relative mass. Black points correspond to \(r_c<r_+\), while green points
correspond to \(r_c>r_+\). The plot shows whether the radial image of the
strong-branch magnetic vacuum lies outside or inside the weak-exterior horizon.

This distinction is physically important because \(r_c\) is the radial image of a critical point of the constitutive map. At \(P=P_0\), the local inverse \(P(\Fcal)\) is not regular and the extraordinary optical cone becomes degenerate. If the corresponding strong-branch radius lies outside the horizon, a multibranch continuation reaching the magnetic vacuum would encounter this degeneracy in the exterior region. If it lies inside the horizon, the strong-branch degeneracy is hidden from the weak exterior region.

\FloatBarrier

\section{Conclusions and outlook}
\label{sec:conclusions}

We have constructed magnetically charged black-hole configurations in
single-invariant Pleba\'nski NLED models that admit stable Lorentz-violating
magnetic vacua. The analysis combines three ingredients: the Hamiltonian
stability conditions for nonzero magnetic vacua, the nonlinear constitutive map
relating \(P\) and the physical invariant \(\Fcal\), and the gravitational
embedding produced by a physical magnetic charge. This allowed us to track how
a stable vacuum of the flat-space Hamiltonian theory is represented in the
radial branch structure of a magnetically charged spacetime.

The principal result is that the stable magnetic vacuum is not merely an
energetically admissible background. In the gravitational configuration it is
mapped to a critical point of the constitutive relation and to a degeneracy of
the extraordinary optical diagnostic. The corresponding radial scale is a
strong-branch quantity, while the black-hole horizon used for comparison belongs
to the weak exterior geometry. This separation is the origin of the
hidden/exposed classification developed in the paper.

The rational, logarithmic, and exponential models show that this mechanism is
not tied to a single functional form of the Pleba\'nski potential. The rational
asymmetric model provides the clearest numerical example of the hidden/exposed
transition and exhibits a finite exposed mass window. The logarithmic and
exponential cases display the same branch-space mechanism, although with
different weak-field charge normalization and smaller exposed windows for the
representative parameters considered. Across the three models, the local
strong-field behavior remains Reissner--Nordstr\"om-like. Therefore, the
mechanism identified here should not be interpreted as a regularization of the
magnetic core.

The main contribution of our work is instead to show that stable
Lorentz-violating magnetic vacua can generate branch-dependent optical
degeneracy in gravitational NLED backgrounds. This degeneracy is not a
curvature singularity and is not itself a spacetime horizon; its relevance is established
by comparing its radial image with the weak-exterior horizon. The
analysis also clarifies why a single-valued Hamiltonian theory may nevertheless
lead to a multibranch radial description after the constitutive map is inverted.
Accordingly, no singular optical signature at \(r=r_c\) is implied for a probe confined to the weak exterior branch; determining whether the strong branch participates in a global physical configuration requires an additional branch-selection or continuation prescription.

Several issues remain open. A global treatment would require a prescription for
continuing solutions through the turning points of the constitutive map, and
the behavior of perturbations near the magnetic vacuum should be analyzed
without assuming a regular inverse \(P(\Fcal)\). These questions are natural
next steps toward understanding the causal and dynamical role of
Lorentz-violating vacua in nonlinear electrodynamics coupled to gravity.

\appendix

\section{Numerical construction of the branch plots}
\label{app:numerical-branch-plots}

For a given potential \(\Vhat(P)\), the constitutive map is
\begin{equation}
\Fcal(P)=P\Vhat_P(P)^2.
\label{eq:app-Fmap}
\end{equation}
Its critical points are determined by
\begin{equation}
\frac{\dd\Fcal}{\dd P}=\Vhat_P(P)\Sm(P),
\qquad
\Sm(P)=\Vhat_P(P)+2P\Vhat_{PP}(P).
\label{eq:app-critical}
\end{equation}
Provided \(\Vhat_P\neq0\), the roots of \(\Sm(P)=0\) are turning points of the constitutive map. The physical magnetic charge gives
\begin{equation}
\frac{Q_m^2}{2r^4}=\Fcal(P),
\label{eq:app-Fr}
\end{equation}
and hence the parametric radial coordinate
\begin{equation}
r(P)=\left[\frac{Q_m^2}{2\Fcal(P)}\right]^{1/4}.
\label{eq:app-rP}
\end{equation}
The radial branch plots are generated as \((r(P),P)\). The optical diagnostic is plotted as \((r(P),\chi(P))\), where
\begin{equation}
\chi(P)=\frac{\Sm(P)}{\Vhat_P(P)}.
\label{eq:app-chi}
\end{equation}
The weak, intermediate, and strong branches are selected by the intervals between successive positive critical points of \(\Fcal(P)\). For the rational example used in the main text, \(P_-\) is the weak-branch turning point and \(P_0\) is the stable magnetic vacuum.

\section{Evaluation of the mass integral}
\label{app:mass-integral}

The metric function depends on
\begin{equation}
I(r)=\int_r^\infty x^2\rho_m(P(x))\,\dd x.
\label{eq:app-Ir}
\end{equation}
Since \(P(r)\) is not generally available as a global single-valued function,
the integral is evaluated parametrically along the weak exterior branch. Using
Eq.~\eqref{eq:app-rP}, one obtains
\begin{equation}
\frac{\dd r}{\dd P}=-\frac{r(P)}{4}\frac{\Fcal'(P)}{\Fcal(P)}.
\label{eq:app-dr-dP}
\end{equation}
On the weak exterior branch \(P\to0\) as \(r\to\infty\), and \(\dd r/\dd P<0\). Therefore, if the radius \(r\) corresponds to \(P=P_r\),
\begin{equation}
I(P_r)=\int_0^{P_r} r(P)^2\rho_m(P)\left(-\frac{\dd r}{\dd P}\right)\dd P.
\label{eq:app-I-change}
\end{equation}
Using Eq.~\eqref{eq:app-dr-dP},
\begin{equation}
I(P_r)=\frac14\int_0^{P_r}r(P)^3\rho_m(P)\frac{\Fcal'(P)}{\Fcal(P)}\,\dd P.
\label{eq:app-IP}
\end{equation}
Equivalently,
\begin{equation}
I(P_r)=\frac14\int_0^{P_r}r(P)^3\rho_m(P)\frac{\Vhat_P(P)\Sm(P)}{\Fcal(P)}\,\dd P.
\label{eq:app-IP-Sm}
\end{equation}
The metric function along the weak exterior branch is then
\begin{equation}
f(P;M)=1-\frac{2M}{r(P)}+\frac{2I(P)}{r(P)}.
\label{eq:app-fP}
\end{equation}

The horizon condition along the weak exterior branch may also be written as
\[
M=M_h(P),\qquad
M_h(P)=\frac{1}{2}\left[r(P)+2I(P)\right].
\]
For fixed nonlinear parameters, the critical mass is obtained by minimizing
this function over the weak branch,
\[
M_{\rm crit}=\min_{0<P\leq P_-}M_h(P).
\]
This is the threshold mass for the appearance of an outer horizon on the
weak exterior geometry.

In the numerical implementation, \(M_{\rm crit}\) is obtained by minimizing
\(M_h(P)\) on the weak interval \(0<P\leq P_-\). The value \(P_w(r_c)\) is found
by solving \(r(P_w)=r_c\) on the weak branch, and then \(M(r_c)=M_h(P_w)\). For a
given mass \(M\), the outer horizon \(r_+\) is obtained as the largest root of
\(f(P;M)=0\) on the weak exterior branch.

The endpoint \(P=0\) corresponds to spatial infinity and produces an integrable singularity. If
\begin{equation}
\Vhat_P(P)=-a+O(P),
\qquad a>0,
\label{eq:app-a}
\end{equation}
then
\begin{equation}
\Fcal(P)=a^2P+O(P^2),
\qquad
\rho_m(P)=aP+O(P^2),
\end{equation}
and the integrand
\begin{equation}
J(P) \equiv\frac14r(P)^3\rho_m(P)\frac{\Fcal'(P)}{\Fcal(P)}
\label{eq:app-J}
\end{equation}
behaves as
\begin{equation}
J(P)\sim A P^{-3/4},
\qquad
A=\frac14\left(\frac{Q_m^2}{2a^2}\right)^{3/4}a.
\label{eq:app-A}
\end{equation}
The singularity is integrable. Numerically one writes
\begin{equation}
J(P)=AP^{-3/4}+J_{\rm reg}(P),
\end{equation}
and evaluates
\begin{equation}
I(P_r)=4AP_r^{1/4}+\int_0^{P_r}J_{\rm reg}(P)\,\dd P.
\label{eq:app-Ireg}
\end{equation}
For Maxwell theory, \(\Vhat(P)=-P\), this gives \(I(r)=Q_m^2/(2r)\) and therefore recovers the Reissner--Nordstr\"om metric.

\section*{Declarations}

\bmhead{Funding}
R. L. acknowledges partial support from CONAHCyT-M\'exico under Grant No. CBF-2023-2024-1937.

\bmhead{Conflict of interest}
The authors declare that they have no conflict of interest.

\bmhead{Data availability}
All numerical data supporting the results presented in this article are included in the manuscript.

\bmhead{Code availability}
The numerical routines used to generate the figures and tables are available from the corresponding author upon reasonable request.

\bmhead{Author contribution}
All authors contributed to the conceptual development, calculations, discussion, and writing of the manuscript.


\begin{thebibliography}{99}

\bibitem{BornInfeld1934}
M.~Born and L.~Infeld,
``Foundations of the new field theory,''
Proc. R. Soc. Lond. A \textbf{144}, 425 (1934).

\bibitem{BialynickiBirula1983}
I.~Bialynicki-Birula,
``Nonlinear electrodynamics: Variations on a theme by Born and Infeld,''
in \emph{Quantum Theory of Particles and Fields}, World Scientific, Singapore (1983), pp.~31--48.

\bibitem{Boillat1970}
G.~Boillat,
``Nonlinear electrodynamics: Lagrangians and equations of motion,''
J. Math. Phys. \textbf{11}, 941 (1970).

\bibitem{Novello2000}
M.~Novello, V.~A. De Lorenci, J.~M. Salim and R.~Klippert,
``Geometrical aspects of light propagation in nonlinear electrodynamics,''
Phys. Rev. D \textbf{61}, 045001 (2000), arXiv:9911085 [gr-qc].

\bibitem{ObukhovRubilar2002}
Y.~N. Obukhov and G.~F. Rubilar,
``Fresnel analysis of wave propagation in nonlinear electrodynamics,''
Phys. Rev. D \textbf{66}, 024042 (2002),  arXiv:0204028 [gr-qc].

\bibitem{Schellstede2016}
G.~O. Schellstede, V.~Perlick and C.~L\"ammerzahl,
``On causality in nonlinear vacuum electrodynamics of the Pleba\'nski class,''
Annalen Phys. \textbf{528}, 738 (2016), arXiv:1604.02545 [gr-qc].

\bibitem{ShabadUsov2011}
A.~E. Shabad and V.~V. Usov,
``Effective Lagrangian in nonlinear electrodynamics and its properties of causality and unitarity,''
Phys. Rev. D \textbf{83}, 105006 (2011), arXiv:1101.2343 [hep-th].

\bibitem{RussoTownsend2023}
J.~G. Russo and P.~K. Townsend,
``Nonlinear electrodynamics without birefringence,''
JHEP \textbf{01}, 039 (2023), arXiv:2211.10689 [hep-th].

\bibitem{RussoTownsend2024Causality}
J.~G. Russo and P.~K. Townsend,
``Causality and energy conditions in nonlinear electrodynamics,''
JHEP \textbf{06}, 191 (2024), arXiv:2404.09994 [hep-th].

\bibitem{AyonBeatoGarcia1998}
E.~Ay\'on-Beato and A.~Garc\'ia,
``Regular black hole in general relativity coupled to nonlinear electrodynamics,''
Phys. Rev. Lett. \textbf{80}, 5056 (1998), arXiv:9911046 [gr-qc].

\bibitem{AyonBeatoGarcia1999}
E.~Ay\'on-Beato and A.~Garc\'ia,
``New regular black hole solution from nonlinear electrodynamics,''
Phys. Lett. B \textbf{464}, 25 (1999), arXiv:9911174 [hep-th].

\bibitem{AyonBeatoGarcia2000Bardeen}
E.~Ay\'on-Beato and A.~Garc\'ia,
``The Bardeen model as a nonlinear magnetic monopole,''
Phys. Lett. B \textbf{493}, 149 (2000), arXiv:0009077 [gr-qc].

\bibitem{Hayward2006}
S.~A. Hayward,
``Formation and evaporation of nonsingular black holes,''
Phys. Rev. Lett. \textbf{96}, 031103 (2006), arXiv:0506126 [gr-qc].

\bibitem{BalartVagenas2014}
L.~Balart and E.~C. Vagenas,
``Regular black holes with a nonlinear electrodynamics source,''
Phys. Rev. D \textbf{90}, 124045 (2014), arXiv:1408.0306 [gr-qc].

\bibitem{FanWang2016}
Z.-Y.~Fan and X.~Wang,
``Construction of regular black holes in general relativity,''
Phys. Rev. D \textbf{94}, 124027 (2016), arXiv:1610.02636 [gr-qc].

\bibitem{Bronnikov2001}
K.~A. Bronnikov,
``Regular magnetic black holes and monopoles from nonlinear electrodynamics,''
Phys. Rev. D \textbf{63}, 044005 (2001), arXiv:0006014 [gr-qc].

\bibitem{Bronnikov2017}
K.~A. Bronnikov,
``Nonlinear electrodynamics, regular black holes and wormholes,''
Int. J. Mod. Phys. D \textbf{27}, 1841005 (2018), arXiv:1711.00087 [gr-qc].

\bibitem{Bronnikov2022}
K.~A. Bronnikov,
``Regular black holes sourced by nonlinear electrodynamics,'' in \emph{Regular Black Holes}, Springer Series in Astrophysics and Cosmology,
Springer, Singapore (2023), pp.~37--67, arXiv:2211.00743 [gr-qc].

\bibitem{Dymnikova2004}
I.~Dymnikova,
``Regular electrically charged structures in nonlinear electrodynamics coupled to general relativity,''
Class. Quant. Grav. \textbf{21}, 4417 (2004), arXiv:0407072 [gr-qc].

\bibitem{GibbonsRasheed1995}
G.~W. Gibbons and D.~A. Rasheed,
``Electric-magnetic duality rotations in non-linear electrodynamics,''
Nucl. Phys. B \textbf{454}, 185 (1995), arXiv:9506035 [hep-th].

\bibitem{SalazarGarciaPlebanski1987}
I.~H. Salazar, A.~Garc\'ia and J.~Pleba\'nski,
``Duality rotations and type D solutions to Einstein equations with nonlinear electromagnetic sources,''
J. Math. Phys. \textbf{28}, 2171 (1987).

\bibitem{Bandos2020}
I.~Bandos, K.~Lechner, D.~Sorokin and P.~K. Townsend,
``A non-linear duality-invariant conformal extension of Maxwell's equations,''
Phys. Rev. D \textbf{102}, 121703(R) (2020), arXiv:2007.09092 [hep-th].

\bibitem{Kosyakov2020}
B.~P. Kosyakov,
``Nonlinear electrodynamics with the maximum allowable symmetries,''
Phys. Lett. B \textbf{810}, 135840 (2020), arXiv:2007.13878 [hep-th].

\bibitem{FloresAlfonso2020}
D.~Flores-Alfonso, B.~A. Gonz\'alez-Morales, R.~Linares and M.~Maceda,
``Black holes and gravitational waves sourced by non-linear duality rotation-invariant conformal electromagnetic matter,'' Phys. Lett. B \textbf{812}, 136011 (2021),
arXiv:2011.10836 [gr-qc].

\bibitem{Plebanski1970}
J.~Pleba\'nski,
\emph{Lectures on Non-linear Electrodynamics},
Nordita, Copenhagen (1970).

\bibitem{EscobarPotting2020B}
C.~A. Escobar and R.~Potting,
``Nonlinear vacuum electrodynamics and spontaneous breaking of Lorentz symmetry,''
Int. J. Mod. Phys. A \textbf{35}, no.~27, 2050174 (2020),
arXiv:1810.01677 [hep-th].

\bibitem{EscobarPotting2020}
C.~A. Escobar and R.~Potting,
``Degenerate behaviour in the Pleba\'nski formulation of nonlinear electrodynamics,''
Phys. Scripta \textbf{95}, 065218 (2020), arXiv:2004.01852 [hep-th].

\bibitem{Kostelecky2004}
V.~A. Kosteleck\'y,
``Gravity, Lorentz violation, and the standard model,''
Phys. Rev. D \textbf{69}, 105009 (2004), arXiv:0312310 [hep-th].

\bibitem{BluhmKostelecky2005}
R.~Bluhm and V.~A. Kosteleck\'y,
``Spontaneous Lorentz violation, Nambu-Goldstone modes, and gravity,''
Phys. Rev. D \textbf{71}, 065008 (2005), arXiv:0412320 [hep-th].

\bibitem{AltschulBaileyKostelecky2010}
B.~Altschul, Q.~G. Bailey and V.~A. Kosteleck\'y,
``Lorentz violation with an antisymmetric tensor,''
Phys. Rev. D \textbf{81}, 065028 (2010), arXiv:0912.4852 [gr-qc].

\bibitem{EscobarMartinRuiz2017}
C.~A. Escobar and A.~Mart\'in-Ruiz,
``On the equivalence between bumblebee models and electrodynamics in a non-linear gauge,''
Phys. Rev. D \textbf{95}, 095006 (2017), arXiv:1703.01171 [hep-th].

\bibitem{LVVacuaWork}
E.~Pl{\'a}cido-Flores, R.~Linares, V.~L{\'o}pez and C.~A.~Escobar,
``Stable magnetic Lorentz-violating vacua in gauge-invariant nonlinear electrodynamics,''
Eur. Phys. J. C \textbf{86}, no.~6, 619 (2026),
arXiv:2605.03341 [hep-th].

\bibitem{Abramowitz:1965}
M. Abramowitz and I.A. Stegun, \emph{Handbook of Mathematical Functions with Formulas, Graphs, and Mathematical Tables}, Dover Publications, New York (1965).

\end{thebibliography}
\end{document}